\PassOptionsToPackage{table}{xcolor}
\documentclass[acmsmall,nonacm]{acmart}

\usepackage{booktabs}
\usepackage{multirow}
\usepackage{xspace}
\usepackage{tcolorbox}
\usepackage{pifont}
\usepackage{colortbl}
\definecolor{g1}{HTML}{EEF6EE}
\definecolor{g2}{HTML}{D5EAD5}
\definecolor{g3}{HTML}{B5DBB5}
\definecolor{g4}{HTML}{8DC88D}
\newcommand{\n}[1]{{\color{black!55}\footnotesize #1}}
\definecolor{findingbg}{HTML}{F4F3EF}     
\definecolor{findingaccent}{HTML}{A63D3C} 
\newtcolorbox{finding}{
  colback=findingbg, colframe=findingaccent,
  boxrule=0pt, leftrule=2pt, arc=1.5pt,
  left=5pt, right=5pt, top=2pt, bottom=2pt,
  before skip=3pt, after skip=3pt,
  fontupper=\small}
\definecolor{codeframe}{HTML}{B8B4AC}
\newtcolorbox{codebox}{
  colback=findingbg, colframe=codeframe,
  boxrule=0.4pt, arc=1.5pt,
  left=6pt, right=6pt, top=1pt, bottom=1pt,
  before skip=4pt, after skip=4pt}

\newcommand{\ToolName}{LicLocator\xspace}

\newcommand{\rev}[1]{{\color{black}#1}}

\begin{document}

\setlength{\textfloatsep}{8pt plus 2pt minus 3pt}
\setlength{\floatsep}{7pt plus 2pt minus 2pt}
\setlength{\intextsep}{8pt plus 2pt minus 2pt}
\setlength{\abovecaptionskip}{4pt}
\setlength{\belowcaptionskip}{0pt}

\title{How Are Agent Skills Licensed? Prevalence, Consistency, Evolution, and Conflicts}

\author{Wenbo Guo}
\affiliation{%
  \institution{Nanyang Technological University}
  \country{Singapore}}
\email{honywenair@gmail.com}

\author{Kaixuan Li}
\authornote{Corresponding author.}
\affiliation{%
  \institution{Nanyang Technological University}
  \country{Singapore}}
\email{kaixuan.li@ntu.edu.sg}

\author{Yang Liu}
\affiliation{%
  \institution{Nanyang Technological University}
  \country{Singapore}}
\email{yangliu@ntu.edu.sg}

\renewcommand{\shortauthors}{Guo et al.}

\begin{abstract}
\label{sec:abstract}
\rev{Large-language-model agents gain new capabilities from agent skills, which are directories of
instructions, scripts, and reference files that an agent loads at runtime. Public marketplaces
now distribute more than a million skills. Package ecosystems support licensing with
validated metadata, packaged license files, and compatibility checks, but skills have none of these.
The \texttt{license} field in the skill specification is optional free text that no marketplace
validates, and to our knowledge no prior work has measured how skills are licensed.
We present the first large-scale measurement of skill licensing. Over nine months, we collected
1.18 million unique skills from the ClawHub registry, the SkillsMP aggregator, and 23 vendors,
and analyzed about 942,000 of them. Authors may state a license in free text at six locations
in a skill directory. We built \ToolName to read all six, and it detects licensed skills with 99.75\%
accuracy on 2,000 manually labeled skills. We study the prevalence, consistency, evolution, and
conflicts of skill licenses. We find that 85.7\% of skills state no license, and 22\% of the licensed
skills state it only outside the field that installers read. ClawHub applies
an \texttt{MIT-0} label under a platform policy, which contradicts 87.7\% of the authors who declare
a license. Two in five unlicensed SkillsMP skills should have inherited a license from their
repository. One in 17 skills with multiple versions changes its licensing. Among the 1,000
most-installed licensed skills, 7.3\% of pairs cannot be used together in a closed commercial
service. When unlicensed skills count as granting no rights, 95\% of pairs contain a skill
with unknown or restrictive terms. We provide recommendations for authors, marketplaces, agent
runtimes, and specification maintainers. After our report, SkillsMP
changed its indexing pipeline to show the repository license when a skill declares none.}
\end{abstract}

\maketitle

\section{Introduction}
\label{sec:introduction}

Large-language-model (LLM) agents act by invoking external
capabilities~\cite{yao2023react,schick2023toolformer,qin2025toollearning,wang2024agentsurvey}, and in
software engineering they already resolve real repository
issues~\cite{jimenez2024swebench,yang2024sweagent}. Agent skills have become the
packaging format through which agents acquire these capabilities. A skill bundles
natural-language instructions, executable scripts, and reference resources into a
directory that a compatible agent discovers and loads at runtime~\cite{agentskillsspec}.
Within months of the format's introduction, a distribution economy formed around
it~\cite{ling2026skills,wang2026skillcorpus}. The ClawHub registry serves 79,340
skills, the SkillsMP aggregator indexes more than two million skill directories scraped from
public repositories, and 23 vendors from Anthropic to Google ship official collections.
Skills are installed from public marketplaces, composed at runtime, and updated
silently. They are therefore a new class of third-party dependency and carry the
supply-chain risks of one~\cite{ohm2020backstabber,ladisa2023sok}.

From distribution packages to npm modules, earlier classes of third-party dependency came with a licensing infrastructure.
Package registries validate a license field against SPDX, packages ship a license
file, and compliance tools check the obligations of a dependency tree before
release~\cite{li2025slr}. Skills have none of these, and the fragments that exist can
mislead. Consider a skill on ClawHub whose README and bundled license file both state AGPL-3.0, the
strongest network copyleft, under which a service that runs a modified version must
publish its source. The marketplace page labels the skill \texttt{MIT-0}, a
platform-wide policy that promises unconditional use without even attribution, and
the skill has been installed 2,836 times under that label. Every installer who trusted
the label and runs the skill in a closed commercial service carries a copyleft
obligation that the interface did not show. \rev{On the same registry} the label contradicts the author's declaration for 261 AGPL skills, and
wherever an author declares anything at all, the label contradicts them 87.7\% of the
time.

Existing license tooling does not transfer to skills, because three properties of
skills break the assumptions it inherits from package ecosystems.
\emph{First, the declaration layer is unconstrained.} The skill specification treats
the \texttt{license} field as optional free text~\cite{agentskillsspec}, no marketplace
validates it, and no convention fixes where a license must live. We observe license
information at six locations inside a skill and two outside it, with no defined
precedence among them.
\emph{Second, the artifact is hybrid.} A single skill mixes prose instructions, executable
code, third-party reference content, and dependency manifests. Copyright treats these
layers differently, and one free-text field cannot describe them jointly. Tools built to
read \texttt{LICENSE} files and registry
metadata~\cite{german2010sentence,xu2023lidetector,scancode} find little to read here,
since only 1.7\% of skills ship a license file at all.
\emph{Third, composition happens at runtime.} An agent selects and chains skills per
task, so the effective dependency graph exists only during execution. Two individually
compliant skills can therefore form a non-compliant combination that no per-artifact
audit anticipates, a compositional failure already documented for safety
properties~\cite{wang2026collide}. \rev{For skills, compliance also depends on the set that an agent combines.}

Despite intensive study of skill ecosystems, their licensing has not been measured.
Researchers have examined skills for security
vulnerabilities~\cite{liu2026wild,hossain2026skillvetbench,saha2026skillmd},
least-privilege enforcement~\cite{wu2026skillscope}, clone
propagation~\cite{zhu2026latentreuse}, and compositional safety
risk~\cite{wang2026collide}. \rev{Prior work analyzes} licensing in traditional
package ecosystems~\cite{li2025slr,xu2023lidetector,xu2025variants,cui2025llmlicense}.
To our knowledge the intersection of the two is empty, and practitioners have begun to raise
the question themselves~\cite{discussion379}.

To this end, we conducted the first large-scale empirical study of licensing in agent
skill ecosystems. Over nine months, from January to September 2026, we collected
1,366,631 skill versions covering 1,183,204 unique skills from the ClawHub registry,
the SkillsMP aggregator, and the official collections of 23 vendors. After removing
incomplete downloads and duplicates, the analyzed skill dataset holds 942,417 skills,
75,775 from the registry, 862,301 from the aggregator, and 4,341 from vendors,
together with 245,065 versions of the 71,802 skills that were published more than
once. Because declarations are free text spread over a directory, we wrote rules that
locate candidate text at six locations and separate a skill's own license from the
licenses of what it describes, and implemented them in \ToolName, which matches the
text against the SPDX license index with ScanCode. We evaluated it on a separate sample of 2,000 skills labeled independently by two
experts, and it reports the presence of a license with 99.75\% accuracy and the exact set of licenses for 985 of 997 licensed
skills.

Four research questions examine license information at increasing depth, asking
whether it exists, whether it \rev{is consistent}, whether it persists, and whether it
composes.
\begin{itemize}
  \item \textbf{RQ1 (Prevalence \& Form).} How prevalent are license declarations,
  where do they appear, what do they say, and which skills carry them? \emph{85.7\% of skills state no license. Of the 14.3\% that do, 22\% state it only outside the
  frontmatter field that installers read. Declared licenses are 89.7\% permissive and
  71.5\% MIT alone, with a tail of 8,929 restrictive declarations. Licensing follows
  packaging. Registry skills and script-bearing skills are licensed 1.7 to 2.1 times
  as often as the rest, while \rev{download counts} and vendor status do not matter.}
  \item \textbf{RQ2 (Consistency).} When several license signals exist for one skill,
  in its files, at its registry, and in its source repository, do they agree? \emph{Locations inside a skill disagree 5.8\% of the time. The
  registry's \texttt{MIT-0} label contradicts 87.7\% of the authors who declare and
  relabels 1,613 proprietary, copyleft, and non-commercial skills as freely reusable.
  \rev{On SkillsMP, 42.8\% of the unlicensed skills come from a licensed
  repository}, \rev{so many licenses are lost in distribution.}}
  \item \textbf{RQ3 (Evolution).} Are declarations stable across versions? \emph{One
  multi-version skill in 17 changes its licensing. Additions outnumber removals, but
  removals and switches arrive in author-sized batches, and a switch weakens the terms
  2.8 times as often as it tightens them.}
  \item \textbf{RQ4 (Conflicts).} Do the declared obligations conflict, within a skill and across the skills an agent installs? \emph{Within a
  skill, \rev{one multi-location skill in 69 states terms that contradict each other.} Among the 1,000 most-installed licensed skills, 37 restrictive members make
  7.3\% of pairs unusable in a closed commercial service, once unlicensed skills
  count as granting no rights, 95\% of pairs in the top-1,000 contain a member
  with unknown or restrictive terms, and 2.4\% of licensed skills declare a dependency whose license they cannot satisfy.}
\end{itemize}

These findings share one cause. \rev{The license of a skill depends on how the skill was packaged and distributed, because no stage of the ecosystem maintains it.} It is stated
outside the directory, overwritten at the registry, lost at the aggregator, and not
checked at composition. Each of these failures has a remedy that package ecosystems
adopted long ago, and we spell them out for skill authors, registry and aggregator
operators, agent runtimes, and specification maintainers. \rev{We reported our findings to
SkillsMP, which confirmed the issue and changed its indexing pipeline. A skill that
declares no license is now shown with the license of its repository
(Section~\ref{sec:impact}).} In summary, this paper makes
the following contributions:
\begin{itemize}
  \item \textbf{The first measurement of skill licensing.} An ecosystem-scale study
  over 942,417 skills from a registry, an aggregator, and 23 vendors, plus 245,065
  versions.
  \item \textbf{Rules for license detection in skills.} A rule set, derived from three rounds of
  manual review, that locates declarations at six locations and separates a skill's own license
  from the licenses of what it describes, implemented in \ToolName with 99.75\% accuracy on a
  separate, manually labeled sample.
  \item \textbf{Findings along four dimensions.} \rev{Measurements of the prevalence, consistency, evolution, and composition of skill licenses,} including
  the first evidence that a marketplace policy overwrites author declarations and a
  term-level accounting of composition conflicts, 165 of which block
  redistribution under any deployment.
  \item \rev{\textbf{Recommendations and practical impact.} Concrete fixes for each stakeholder.
  SkillsMP has already adopted the fix for lost repository licenses.}
\end{itemize}

\section{Background}
\label{sec:background}

\subsection{A Skill and Its Licenses}
\label{sec:bg-skills}

\begin{figure}[t]
\centering
\includegraphics[width=\linewidth]{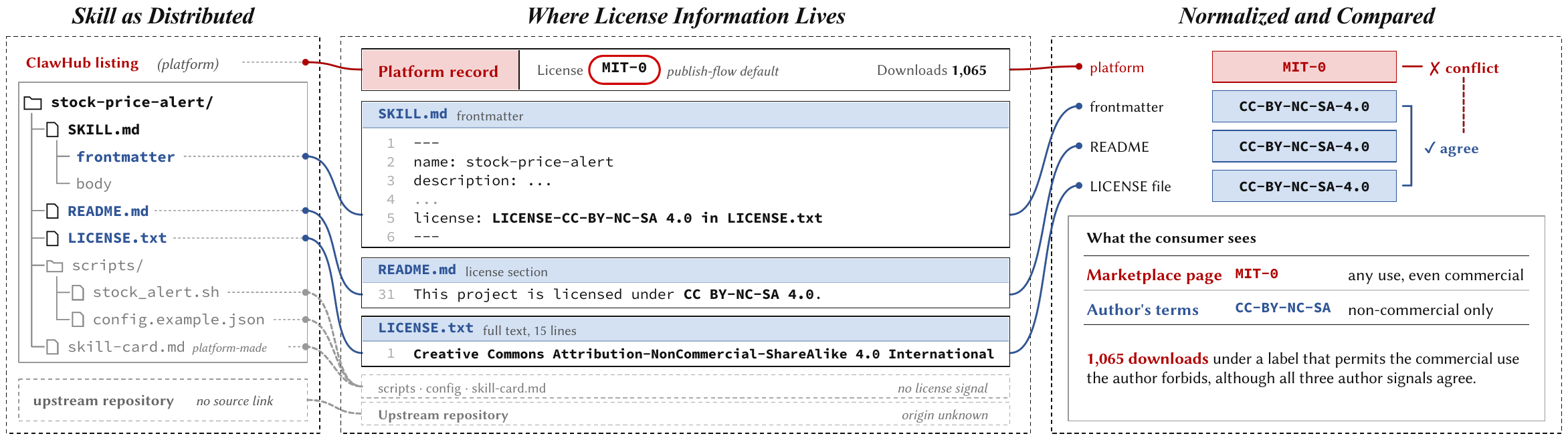}
\caption{A License Conflict in a ClawHub Skill}
\label{fig:case}
\end{figure}

Figure~\ref{fig:case} shows a second ClawHub skill, its marketplace listing, and the license information in its directory. The ClawHub listing of \texttt{stock-price-alert} shows a \texttt{license} of \texttt{MIT-0} and 1,065 downloads. The installed directory says otherwise in three places. Line 5 of the \texttt{SKILL.md} frontmatter reads \texttt{LICENSE-\allowbreak CC-\allowbreak BY-\allowbreak NC-\allowbreak SA 4.0 in LICENSE.txt}, line 31 of the README states the same license, and \texttt{LICENSE.txt} carries its full text. The three author signals agree on \texttt{CC-BY-NC-SA-4.0}, which forbids commercial use. The platform record is the default of the publish flow and the only signal an installer reads. It says any use is permitted, and the skill was downloaded 1,065 times under that label. Two of its seven versions (1.1.0 and 1.2.0) ship without \texttt{LICENSE.txt}, so what a consumer received also depended on when they installed.

\rev{The skill in the figure states its license at three locations, and its scripts carry no license information. In general,} a skill can state its license in six places \rev{inside its directory}, the frontmatter \texttt{license} field, a license file, a package manifest, a license section of the README, a notice in the \texttt{SKILL.md} body, and an SPDX header in a script. Outside it stand the record of the platform that distributes the skill and the repository it was published from. The specification defines only the frontmatter field, as free text with no vocabulary, no validation, and no rule for the other locations~\cite{agentskillsspec}. One skill thus raises the four questions the paper measures, where skills state a license and who does (RQ1), whether the signals of one skill agree across its files, platforms, and copies (RQ2), whether they survive republishing (RQ3), and whether the obligations can be met by the skill and by the set an agent installs (RQ4).

\subsection{License Terms and Names}
\label{sec:bg-licenses}

Open-source licenses all grant reuse rights and differ in the conditions they attach (Table~\ref{tab:bg-spectrum}). \emph{Permissive} licenses ask little beyond attribution. \emph{Copyleft} licenses require derived works to be published under the same license, and the \emph{network copyleft} variant AGPL extends this duty to software offered as an online service, which is how hosted agents operate. \emph{Content} licenses of the Creative Commons family \rev{were written for documents,} and their NC and ND variants forbid commercial use and shared adaptations. \emph{Use-restricted} licenses look like open source but withdraw specific rights, most often commercial hosting or resale. A \emph{proprietary} declaration grants nothing, which is also the legal default for a work with no license at all, because copyright reserves every right to the author until a grant says otherwise. A skill without a declaration is therefore not free to reuse. Conditions from different licenses can also be jointly unsatisfiable, as an obligation to publish source cannot be met by a closed service. We call such a combination a \emph{license conflict}. \rev{The law has not yet settled whether a \texttt{SKILL.md} is copyrightable or whether composing skills creates a derivative work. In practice, the specification defines a \texttt{license} field, and vendors such as Microsoft and OpenAI license their own skills. This paper therefore takes a declared license as the terms under which the author offers the skill.}

\begin{table}[t]
\caption{The License Spectrum}
\label{tab:bg-spectrum}
\footnotesize
\setlength{\tabcolsep}{5pt}
\renewcommand{\arraystretch}{0.92}
\begin{tabular}{@{}lll@{}}
\toprule
Category & Representatives & Core condition on the consumer \\
\midrule
Public domain / zero-obligation & CC0, MIT-0, Unlicense & none \\
Permissive & MIT, Apache-2.0, BSD & keep attribution \\
Weak copyleft & LGPL, MPL & share changes to the licensed component \\
Strong copyleft & GPL & derived works must use the same license \\
Network copyleft & AGPL & same, even when offered as a service \\
Content & CC-BY, CC-BY-SA & attribution, SA adds share-alike \\
Use-restricted & CC-NC, BUSL, SSPL & no commercial use, hosting, or resale \\
Proprietary & (any custom text) & no rights granted by default \\
\bottomrule
\end{tabular}
\end{table}

To reason about licenses at scale they need canonical names. The SPDX standard (ISO/IEC 5962) assigns every common license a short identifier such as \texttt{MIT} or \texttt{AGPL-3.0-or-later}, and an SPDX expression combines identifiers for multi-licensed works, as in \texttt{MIT OR Apache-2.0}~\cite{spdx2021}. Terms with no standard identifier are named through the \texttt{LicenseRef-} prefix, which we use for non-standard declarations such as \texttt{LicenseRef-Proprietary}. Throughout the paper a \emph{declaration} is the raw text an author wrote at one of the six locations, and \emph{identification} maps that text to an SPDX identifier, expression, or \texttt{LicenseRef} name.

\section{Study Design}
\label{sec:evaluation}

\begin{figure}[t]
\centering
\includegraphics[width=\linewidth]{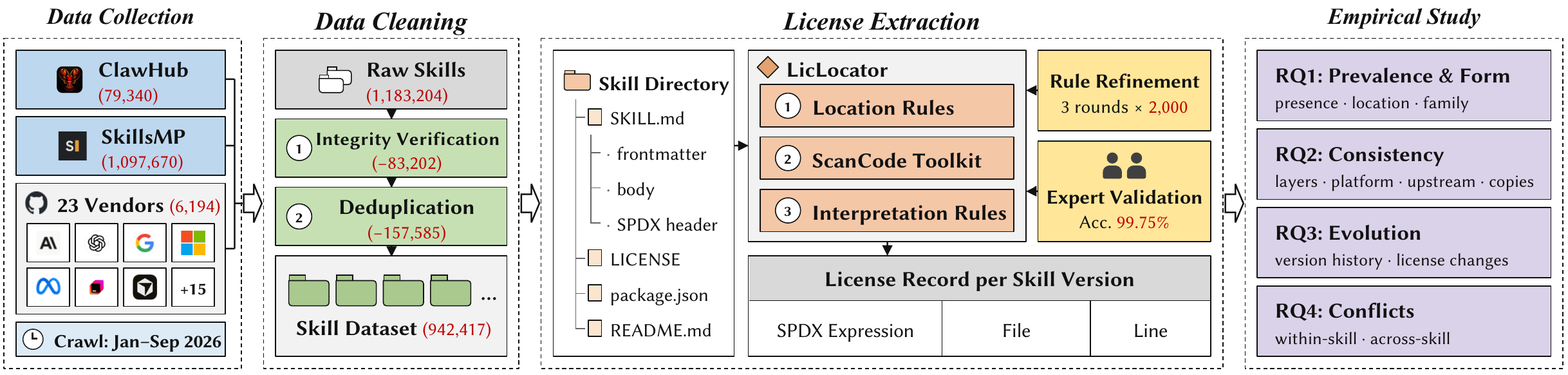}
\caption{Overview of the Study}
\label{fig:pipeline}
\end{figure}

Figure~\ref{fig:pipeline} shows the study design, which consists of four modules.
\textbf{Data Collection}: we collect skills from three sources, SkillsMP, ClawHub, and vendor repositories on GitHub, through scheduled monitoring that saves every version.
\textbf{Data Cleaning}: we verify the integrity of each skill and deduplicate the records.
\textbf{License Extraction}: \ToolName locates every license declaration in a skill directory, identifies the licenses with ScanCode, and interprets the detections into one license record per skill version.
\textbf{Empirical Study}: we use the license records to answer RQ1 to RQ4.

\subsection{Data Collection}
\label{sec:data}

We select data sources according to where skills are published. Most skills are hosted in public GitHub repositories, and SkillsMP indexes these repositories into a single catalog of more than two million skills, so we collect GitHub-hosted skills through SkillsMP. \rev{Smaller hubs such as skills-hub.ai and SkillHub list a few thousand skills, which come largely from repositories that SkillsMP already indexes.} Not every skill lives on GitHub. ClawHub is the official registry of OpenClaw and receives skills that authors upload directly, some of which appear in no public repository, so we collect ClawHub to reach skills that SkillsMP cannot, and ClawHub also assigns a platform license to every version it hosts, which lets us compare that license with the author's declaration. SkillsMP and ClawHub together cover community-authored skills. To examine whether official skills are licensed differently, we further collect the skills that 23 AI and developer-tool vendors publish in their own GitHub organizations and measure them as a reference group under the same procedure. Table~\ref{tab:sources} summarizes the three sources.

\begin{table}[t]
\centering
\caption{Skill Dataset Collection and Cleaning}
\label{tab:sources}
\footnotesize
\setlength{\tabcolsep}{4pt}
\renewcommand{\arraystretch}{0.92}
\begin{tabular}{@{}llcrrrrr@{}}
\toprule
 & & & & & \multicolumn{2}{c}{Removed} & \\
\cmidrule(lr){6-7}
Type & Source & Window (2026) & Versions & Skills & Incomplete & Duplicate & Analyzed \\
\midrule
Registry   & ClawHub    & Jan 4--Sep 9   & 207{,}231     & 79{,}340      & 75       & 3{,}490   & 75{,}775 \\
Aggregator & SkillsMP   & Jan 29--Sep 9  & 1{,}152{,}489 & 1{,}097{,}670 & 83{,}045 & 152{,}324 & 862{,}301 \\
Vendor     & 23 vendors & Mar 11--Sep 14 & 6{,}911       & 6{,}194       & 82       & 1{,}771   & 4{,}341 \\
\midrule
\multicolumn{3}{@{}l}{Total} & 1{,}366{,}631 & 1{,}183{,}204 & 83{,}202 & 157{,}585 & 942{,}417 \\
\bottomrule
\end{tabular}
\par\smallskip
{\scriptsize\emph{Note:} Versions = skill-version observations. Incomplete = no complete download, a digest mismatch, or no \texttt{SKILL.md}. Duplicate = identical \texttt{SKILL.md} within the same source. Analyzed = latest intact version of each remaining skill.\par}
\end{table}

We crawl ClawHub through its public API and mirror every version of every skill, because RQ3 needs the complete history of each skill. For each skill, the crawler records its metadata, including the publisher, the download count, and the platform-assigned license of every version, and it downloads the files of each version and verifies them against the SHA-256 digests in the version manifest. The mirror contains 207{,}231 versions of 79{,}340 skills. ClawHub reports installations as downloads, and we use the two words interchangeably.

SkillsMP indexes skills from public GitHub repositories, and we collect from it through its public API. We enumerated the catalog by category and keyword in January, when the API imposed no quota, and then monitored new listings as they appeared. SkillsMP later restricted the API to 500 requests per day, which bounds how much of the catalog any collector can retrieve, so of the more than two million skills it now lists our collection reaches 1{,}097{,}670 with 1{,}152{,}489 versions. For each skill, we record its listing metadata, such as the repository URL, author, and star count, and download the skill directory from its source GitHub repository, keyed by the skill identifier and its upstream update time, so a skill that changes upstream is stored as a new version. We skip skills mirrored from ClawHub's repository because the registry crawl already covers them.

\rev{We identify the vendors from the GitHub links that SkillsMP records. We parse the organization of each linked repository and keep the 23 AI and developer-tool companies that publish official skills.} We crawl the vendor group from GitHub, covering 186 repositories in the organizations of the 23 vendors. We match each organization by its exact name, and from repositories that also collect others' skills, such as Composio's curated lists, we keep only the skills the vendor writes. We crawled them on March 11 and September 14. In the second crawl, we compare the git blob SHA-1 of every \texttt{SKILL.md} with our copy and download added or modified skills at a pinned commit.


\subsection{Data Cleaning}
\label{sec:cleaning}

We clean the skill dataset in two steps, and Table~\ref{tab:sources} reports the skills each step removes. \textbf{(1) Integrity verification.} We keep a skill only if its latest intact version is complete and contains a \texttt{SKILL.md}, the one file that the Agent Skills specification requires. Completeness is checked against the SHA-256 digests of ClawHub's version manifests, skipping versions whose files the platform withholds, and against git blob SHA-1 for vendors. SkillsMP publishes no digests, so for its skills we require that the download from GitHub completed. \rev{This step removes 83{,}202 skills, and 82{,}754 of them (99.5\%) are SkillsMP skills that could not be downloaded, mainly because the repository or the skill directory had been removed from GitHub. Most of the others contain no \texttt{SKILL.md}, 63 on ClawHub and 291 on SkillsMP, and 12 ClawHub skills do not match their digests.} We match the file name \texttt{SKILL.md} case-insensitively, strip the multipart wrapper that ClawHub adds to some uploads, and keep skills whose \texttt{SKILL.md} lacks the YAML frontmatter, because they remain publicly distributed and a third of them declare a license in other layers. \textbf{(2) Deduplication.} Within each source, we fingerprint the \texttt{SKILL.md} of every remaining skill by its SHA-256 hash and keep one skill per fingerprint. This step removes 157{,}585 skills, 152{,}324 of them from SkillsMP, because SkillsMP lists every copy of a skill as a separate entry and collection and mirror repositories on GitHub copy skills in bulk. The remaining 942{,}417 skills form the skill dataset.

\subsection{License Extraction}
\label{sec:extraction}

For each skill version, this step determines which licenses its author declares and where each declaration appears. A skill can declare a license in six places, which we call layers: (1) the \texttt{license} field of the \texttt{SKILL.md} frontmatter; (2) a license file at the skill root, such as \texttt{LICENSE} or \texttt{COPYING}; (3) the \texttt{license} field of a package manifest, such as \texttt{package.json} or \texttt{pyproject.toml}; (4) the license section of the README; (5) a license section, a \texttt{License:} line, or a copyright notice in the body of \texttt{SKILL.md}; and (6) an \texttt{SPDX-License-Identifier} header. The layers range from a bare identifier such as \texttt{MIT} to a full license text, and a skill directory often also holds licenses that are not the author's, such as those of bundled dependencies. Neither a general license scanner nor keyword matching handles both conditions, so we built the extraction component of \ToolName.

\ToolName consists of three parts that run in sequence. Location rules select the text in a skill directory that can state the author's own license, ScanCode Toolkit~\cite{scancode} identifies the licenses in that text, and interpretation rules keep the detections that pass a score threshold and map the values ScanCode leaves unidentified to SPDX expressions or to the absence of a license. For one skill version, \ToolName outputs every declared license as an SPDX expression with the file and line of the declaration. We rely on ScanCode because recognizing the many wordings of a license requires a large curated knowledge base, and ScanCode provides one that covers license texts, notices, short references, and SPDX identifiers, returns deterministic results, and is used by compliance services such as ClearlyDefined~\cite{clearlydefined} and the OSS Review Toolkit~\cite{ort}. In contrast, askalono~\cite{askalono} compares a whole file against complete license texts and misses the short values that dominate skill frontmatter. However, ScanCode is designed for source packages, so on a skill directory it misses declarations in forms specific to skills, such as a bare \texttt{MIT} without the surrounding words its rules expect, and it attributes to the skill licenses that belong to others, such as the license of a tool the skill describes. The location rules address both problems before scanning, because a declaration that ScanCode misses cannot be recovered afterward. All rules are deterministic, and ScanCode is unchanged.

The location rules read the files of a skill directory and collect the text of each declaration. They take the \texttt{license} field's value from the frontmatter, the whole file from license files at the skill root, the top-level \texttt{license} field from manifests, and the section under a license heading from the README and the SKILL.md body, plus a \texttt{License:} line near the start or end, a copyright notice that reserves all rights, and an SPDX header from the body. The rules leave out text that states someone else's license, namely generated files such as lock files and marketplace reports, fenced code blocks, and any license section or line whose subject is another project, such as a runtime, library, or upstream (Table~\ref{tab:rules} lists the patterns). License files are scanned whole. Every other collected text is staged twice, once with a \texttt{License:} key in front and once as is, because the keyed copy lets ScanCode identify a bare value such as \texttt{MIT}, which it does not detect alone, while the plain copy lets it match a full sentence such as ``This skill is licensed under the MIT License'', which scores 67 instead of 100 when the key is prepended. ScanCode Toolkit~32.5.0 with SPDX License List~3.27 scans the staged texts, reports each detected license with a score and the matched lines, and pools the detections from both copies. The interpretation rules keep a detection if its score is at least 90, discard the identifiers ScanCode uses for warranty disclaimers and unidentified references, and resolve directly the values ScanCode leaves unidentified, which are exact SPDX identifiers and \texttt{LicenseRef-} names, common aliases such as \texttt{ELv2}, placeholders such as \texttt{TBD} (no license), and Anthropic's proprietary skill license or a bare ``All rights reserved'' notice (proprietary).

We wrote the initial rules from two manually reviewed samples of 2,000 skills and then refined them in three rounds. Each round drew a new random sample without replacement from the skill dataset, disjoint from every earlier sample, and kept 1,000 skills that the rules at that time reported as licensed and 1,000 that they reported as unlicensed. We read every skill in the sample and recorded each declaration the rules had missed and each license they had attributed to the skill from text about someone else's work. Each finding became a rule. We then reran the extended rules on every earlier sample and checked each skill whose result changed against its earlier record, so that a new rule could not undo an earlier correct result, and measured the extended rules on the next round's new sample, from which no rule had been derived. Round~1 added declaration locations and exclusions, round~2 excluded license text about the wrapped tool and files stating that there is no license, and round~3 changed only how a reference to a license file is counted. Figure~\ref{fig:rules}(a) shows the errors found on each round's new sample. Misses fell from 11 to 0, and false positives from 9 to 5, all of which attribute to the skill a license stated for another project's code, data, or assets. Table~\ref{tab:rules} lists the resulting rules by part.

\begin{table}[t]
\centering
\footnotesize
\caption{Pattern Lists of \ToolName}
\label{tab:rules}
\setlength{\tabcolsep}{5pt}
\renewcommand{\arraystretch}{0.92}
\begin{tabular}{@{}lr@{\hspace{16pt}}lr@{}}
\toprule
\textbf{Location} & \textbf{Entries} & \textbf{Interpretation} & \textbf{Entries} \\
\midrule
License heading words & 14 & SPDX identifiers (ScanCode 32.5.0 list) & 1,334 \\
License, notice, README file names & 3 & Alias patterns & 6 \\
Generated-manifest names & 6 & Placeholder values and patterns & 22 \\
Provenance keys of mirror records & 8 & Proprietary and no-license phrases & 7 \\
Other-project cues & 41 & File-reference phrases and URL terms & 15 \\
\bottomrule
\end{tabular}
\end{table}

\begin{figure}[t]
\begin{minipage}[c]{0.575\linewidth}
\centering
\includegraphics[width=\linewidth]{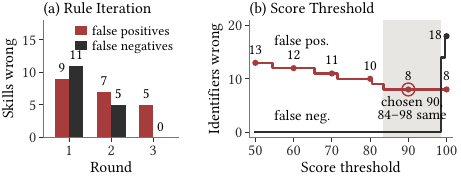}
\caption{Errors of \ToolName by Rule Round and Score Threshold}
\label{fig:rules}
\end{minipage}\hfill
\begin{minipage}[c]{0.39\linewidth}
\centering
\footnotesize
\captionof{table}{Accuracy of \ToolName on the 2,000 Evaluation Skills}
\label{tab:accuracy}
\setlength{\tabcolsep}{6pt}
\renewcommand{\arraystretch}{0.92}
\begin{tabular}{@{}rrrr@{}}
\toprule
\textbf{Accuracy} & \textbf{Precision} & \textbf{Recall} & \textbf{F1} \\
\midrule
99.75\% & 99.70\% & 99.80\% & 99.75\% \\
\bottomrule
\end{tabular}
\end{minipage}
\end{figure}

The score threshold was the one parameter left to set after the rules, and we set it with the round-3 sample. We ran \ToolName on its 2,000 skills with every threshold from 50 to 100 and counted the identifiers that differ from the labeled ones (Figure~\ref{fig:rules}(b)). The presence of a license is the same at every threshold, because 1,459 of the 1,513 detections score 100. Every threshold from 84 to 98 also gives the same identifiers, and the eight wrong identifiers that remain are the five false-positive skills of Figure~\ref{fig:rules}(a) and three misidentified licenses, none of which depends on the threshold. Below 84, partial matches to related licenses add identifiers the text does not support, and above 98, license texts with minor edits are missed. We chose 90, a round value inside that range.

With the rules and the threshold fixed, we evaluated \ToolName on a separate sample of 2,000 skills drawn at random without replacement from the skill dataset. The sample contained none of the skills used to write or refine the rules. Because only about one in seven skills declares a license, we sampled 1,000 skills that the tool reported as licensed and 1,000 that it reported as unlicensed. Two experts independently reviewed and labeled each skill based on the text files in its directory and recorded the stated licenses, without seeing the tool's output. A skill was labeled as licensed if and only if a file in its directory stated license terms for the skill's own content. The experts agreed on 1,997 skills (Cohen's $\kappa = 0.997$). The experts resolved the three disagreements by discussion and jointly reviewed every skill for which the tool's output differed from either label. Against these labels, \ToolName achieved 99.75\% accuracy in detecting license presence (Table~\ref{tab:accuracy}). \rev{Its errors fell from 20 to 12 and then to 5 on the new samples of the three refinement rounds and stayed at 5 on this sample. The rules had therefore converged.} In the three false-positive cases, \ToolName attributed to the skill licenses stated for other subjects, an upstream file, a tool wrapped by the skill, and a website designed by the skill. The two false negatives involved a \texttt{License:} line deep in the body of a long SKILL.md file and a copyright field in the frontmatter. The reported license set exactly matched the annotated set for 985 of the 997 true positives, and the reported file and line were correct for all 997.

\section{Empirical Results}
\label{sec:empirical}

\subsection{RQ1: Prevalence and Form of License Declarations}
\label{sec:rq1}

\begin{figure}[t]
\centering
\includegraphics[width=\linewidth]{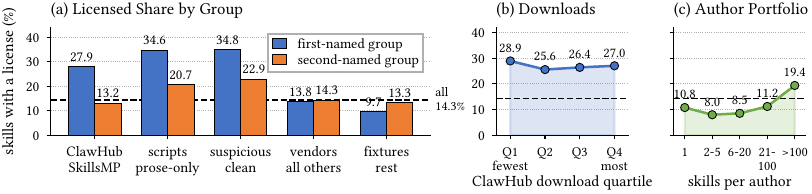}
\caption{RQ1: Who Declares and What They Declare}
\label{fig:rq1}
\end{figure}

We ran \ToolName over the 942,417 analyzed skills (Table~\ref{tab:sources}) and asked for each skill whether any file in its directory states license terms, where, and which terms. Table~\ref{tab:rq1} breaks the licensed skills down by source, declaration location, and license family, with cells shaded by their share of that source's licensed skills, and Figure~\ref{fig:rq1} shows who declares and what they declare.

\begin{table}[t]
\centering
\footnotesize
\caption{RQ1: Licensed Skills by Source, Location, and Family}
\label{tab:rq1}
\setlength{\tabcolsep}{5pt}
\renewcommand{\arraystretch}{0.88}
\setlength{\aboverulesep}{0.25ex}\setlength{\belowrulesep}{0.4ex}
\begin{tabular}{@{}l r@{\hspace{5pt}}r r@{\hspace{5pt}}r r@{\hspace{5pt}}r r@{\hspace{5pt}}r@{}}
\toprule
 & \multicolumn{2}{c}{ClawHub} & \multicolumn{2}{c}{SkillsMP} & \multicolumn{2}{c}{Vendors} & \multicolumn{2}{c}{All} \\
\cmidrule(lr){2-3}\cmidrule(lr){4-5}\cmidrule(lr){6-7}\cmidrule(lr){8-9}
 & \n{$n$} & \% & \n{$n$} & \% & \n{$n$} & \% & \n{$n$} & \% \\
\midrule
Licensed & \n{21,114} & \textbf{27.9} & \n{113,458} & \textbf{13.2} & \n{598} & \textbf{13.8} & \n{135,170} & \textbf{14.3} \\
\quad declared in the frontmatter field & \n{9,742} & 12.9 & \n{95,193} & 11.0 & \n{495} & 11.4 & \n{105,430} & 11.2 \\
\quad at two or more locations & \n{6,081} & 28.8 & \n{11,912} & 10.5 & \n{17} & 2.8 & \n{18,010} & 13.3 \\
\midrule
\multicolumn{9}{@{}l}{\emph{Declaration location}} \\
Frontmatter field & \n{9,742} & \cellcolor{g4}46.1 & \n{95,193} & \cellcolor{g4}83.9 & \n{495} & \cellcolor{g4}82.8 & \n{105,430} & \cellcolor{g4}78.0 \\
License file      & \n{2,450} & \cellcolor{g3}11.6 & \n{13,612} & \cellcolor{g3}12.0 & \n{103} & \cellcolor{g3}17.2 & \n{16,165} & \cellcolor{g3}12.0 \\
Manifest          & \n{6,741} & \cellcolor{g4}31.9 & \n{8,435} & \cellcolor{g2}7.4 & \n{8} & \cellcolor{g1}1.3 & \n{15,184} & \cellcolor{g3}11.2 \\
README section    & \n{7,654} & \cellcolor{g4}36.3 & \n{7,828} & \cellcolor{g2}6.9 & \n{6} & \cellcolor{g1}1.0 & \n{15,488} & \cellcolor{g3}11.5 \\
SKILL.md body     & \n{2,469} & \cellcolor{g3}11.7 & \n{3,550} & \cellcolor{g2}3.1 & \n{4} & \cellcolor{g1}0.7 & \n{6,023} & \cellcolor{g2}4.5 \\
SPDX header       & \n{4} & 0.0 & \n{273} & \cellcolor{g1}0.2 & \n{0} & 0.0 & \n{277} & \cellcolor{g1}0.2 \\
\midrule
\multicolumn{9}{@{}l}{\emph{License family}} \\
Permissive (MIT, Apache, BSD, ISC) & \n{17,347} & \cellcolor{g4}82.2 & \n{103,389} & \cellcolor{g4}91.1 & \n{550} & \cellcolor{g4}92.0 & \n{121,286} & \cellcolor{g4}89.7 \\
Public domain (MIT-0, CC0, Unlicense) & \n{2,219} & \cellcolor{g3}10.5 & \n{860} & \cellcolor{g1}0.8 & \n{1} & \cellcolor{g1}0.2 & \n{3,080} & \cellcolor{g2}2.3 \\
CC BY / BY-SA     & \n{58} & \cellcolor{g1}0.3 & \n{2,265} & \cellcolor{g1}2.0 & \n{23} & \cellcolor{g2}3.8 & \n{2,346} & \cellcolor{g1}1.7 \\
Proprietary       & \n{1,292} & \cellcolor{g2}6.1 & \n{3,842} & \cellcolor{g2}3.4 & \n{9} & \cellcolor{g1}1.5 & \n{5,143} & \cellcolor{g2}3.8 \\
AGPL              & \n{274} & \cellcolor{g1}1.3 & \n{1,106} & \cellcolor{g1}1.0 & \n{0} & 0.0 & \n{1,380} & \cellcolor{g1}1.0 \\
GPL               & \n{73} & \cellcolor{g1}0.3 & \n{579} & \cellcolor{g1}0.5 & \n{1} & \cellcolor{g1}0.2 & \n{653} & \cellcolor{g1}0.5 \\
LGPL / MPL / EPL  & \n{14} & \cellcolor{g1}0.1 & \n{136} & \cellcolor{g1}0.1 & \n{9} & \cellcolor{g1}1.5 & \n{159} & \cellcolor{g1}0.1 \\
CC NC / ND        & \n{84} & \cellcolor{g1}0.4 & \n{768} & \cellcolor{g1}0.7 & \n{1} & \cellcolor{g1}0.2 & \n{853} & \cellcolor{g1}0.6 \\
Source-available  & \n{19} & \cellcolor{g1}0.1 & \n{722} & \cellcolor{g1}0.6 & \n{0} & 0.0 & \n{741} & \cellcolor{g1}0.5 \\
\bottomrule
\end{tabular}
\end{table}

\textbf{\ding{182} Overall prevalence.}
Of the 942,417 skills, 135,170 (14.3\%, 95\% CI [14.27, 14.41]) state license terms in at least one file, and 807,247 (85.7\%) state none. The frontmatter \texttt{license} field is the only location the specification defines and therefore the one installers read, and it accounts for 105,430 of the licensed skills (11.2\% of all). The other five locations contribute 29,740 licensed skills (22.0\% of the licensed, 3.2\% of all) that the field alone would miss. The sources differ more in licensing than in their use of the field. ClawHub skills are licensed at 27.9\%, more than twice the 13.2\% of SkillsMP (Cram\'er's $V=0.11$), although their frontmatter fields are filled at nearly the same rate, 12.9\% against 11.0\%. The additional licenses on ClawHub are in the files beside SKILL.md, because registry skills are published as packages and arrive with license files, \texttt{package.json} manifests, and READMEs that aggregated repository directories lack. The 23 vendors license 13.8\% of their skills, no more than all other skills, and the rate is bimodal. Microsoft licenses 40.6\% of its 1,136 skills and OpenAI 50.5\% of 111, while Composio, PostHog, JetBrains, Cursor, and Meta license under 1\% of theirs, because they license at repository level, outside the skill directory. Anthropic maintains the specification and licenses 7.9\% of its 391 skills. \rev{All these rates count the licenses in the skill directory, which is what an installer receives. On SkillsMP, another 37.2\% of the skills carry no license themselves although their repository holds one, and RQ2 examines how this license is lost.}

\begin{finding}
\textbf{Finding 1:} \rev{Most skills reach their users without a license. Of all skills, 85.7\% state no license in the directory that is distributed. On SkillsMP, 37.2\% of the skills leave the license behind in their repository, and 44.6\% have none in either place.} \rev{Of the licensed skills, 22\% state their license only in files that installers do not read,} and the registry's higher rate comes almost entirely from such files.
\end{finding}

\textbf{\ding{183} Declaration location.}
Among the 135,170 licensed skills, 78.0\% declare in the frontmatter field, 12.0\% in a license file, 11.5\% in a README section, 11.2\% in a manifest, 4.5\% in the SKILL.md body, and 0.2\% in an SPDX header (Table~\ref{tab:rq1}). The mix depends on the source. On SkillsMP and among vendors more than 80\% of licensed skills use the field, whereas on ClawHub only 46.1\% do, and the README (36.3\%) and the manifest (31.9\%) carry most of the rest. Locations rarely overlap. Of the licensed skills, 117,160 (86.7\%) declare at exactly one location, and for 23,005 of them that location is not the field. The other 18,010 (13.3\%) declare at two or more locations, a share that is 28.8\% among the licensed ClawHub skills but 10.5\% on SkillsMP, and 1,629 ClawHub skills declare at three or more. The locations also carry different licenses. Frontmatter fields are 71.0\% MIT and 18.1\% Apache-2.0, manifests and README sections are 81.7\% and 87.8\% MIT, the default of the package ecosystems their authors come from, and SPDX headers are 54.5\% Apache-2.0. License files differ, with 47.8\% MIT, 37.7\% Apache-2.0, and 8.0\% proprietary terms, more than twice the share at any other location, because skills derived from Anthropic's published examples ship the Apache-2.0 text or the proprietary template as a file.

\textbf{\ding{184} Declared licenses.}
The licensed skills name 107 distinct SPDX identifiers, 66 distinct licenses once version variants and aliases are merged. Of these skills, 1,716 name more than one license, and 581 ship a license file whose text matches no known license. MIT alone covers 71.5\% of licensed skills, 96,701 of them, and with the 23,740 Apache-2.0 skills the two reach 89.1\%, the permissive family as a whole 89.7\% (Table~\ref{tab:rq1}). Public-domain dedications add 2.3\% and concentrate on ClawHub, where the platform policy is MIT-0 and they reach 10.5\% of licensed skills against 0.8\% on SkillsMP. The remaining families are small but carry obligations. Proprietary terms are declared by 5,143 skills (3.8\%), AGPL by 1,380 (1.0\%), GPL by 653, LGPL, MPL, or EPL by 159, Creative Commons non-commercial or no-derivatives terms by 853, and source-available terms such as Commons Clause by 741. Together 8,929 skills, 6.6\% of the licensed ones and 0.95\% of all, impose copyleft, non-commercial, source-available, or proprietary restrictions that an installer expecting MIT would not anticipate. Proprietary terms are twice as common on ClawHub (6.1\%) as on SkillsMP (3.4\%), and strong copyleft terms are almost absent from vendors (one GPL skill, no AGPL). \rev{Licenses written for AI models are almost absent. Only six skills mention one, such as OpenRAIL or the Llama and Gemma licenses, and none adopts it as its own license, since each only notes that the model it calls carries its own terms.} Section~\ref{sec:rq4} measures the conflicts these terms create.

\begin{finding}
\textbf{Finding 2:} \rev{Most licensed skills are permissive, and a small group carries strict terms. Seven licensed skills in ten are MIT and nine in ten are permissive, while 8,929 skills state copyleft, non-commercial, source-available, or proprietary terms. Proprietary terms} are twice as common on the registry, where skills are installed, as on the aggregator.
\end{finding}

\textbf{\ding{185} Who declares.}
Figure~\ref{fig:rq1} sets each group (blue) against its complement (orange), and the group comparisons share one pattern. Declaration follows how a skill is packaged and \rev{says little about how risky it is}. On ClawHub, skills that bundle executable scripts are licensed at 34.6\%, against 20.7\% of prose-only skills ($V=0.16$), and skills flagged suspicious by the platform's security scanner at 34.8\%, against 22.9\% of clean ones ($V=0.13$). Both groups are packaged from full repositories, which include a license file. \rev{Confirmed malicious skills show the opposite. Of the 703 malicious skills that MalSkillBench~\cite{guo2026malskillbench} collected from the wild and confirmed through manual code review, only 11 (1.6\%) state a license. Licenses are thus rare among malicious skills, but a license does not guarantee safety.} \rev{Downloads make} no difference. Across download quartiles the rate stays between 25.6\% and 28.9\% ($V=0.03$), and weighting each skill by its downloads gives 26.2\% of 69.5 million installs, close to the unweighted 27.9\%. On SkillsMP, directories named as fixtures, examples, or templates are licensed at 9.7\% against 13.3\% for the rest ($V=0.02$), and authorship shows the one strong gradient. Skills by authors who publish more than a hundred skills are licensed at 19.4\%, against 8.0--11.2\% for smaller portfolios ($V=0.14$). With samples of this size every difference is significant, so we judge them by effect size, and only source, scripts, security flag, and portfolio size exceed $V=0.1$, all four separating skills packaged from software repositories from skills written as standalone instructions.

\begin{figure}[t]
\centering
\includegraphics[width=\linewidth]{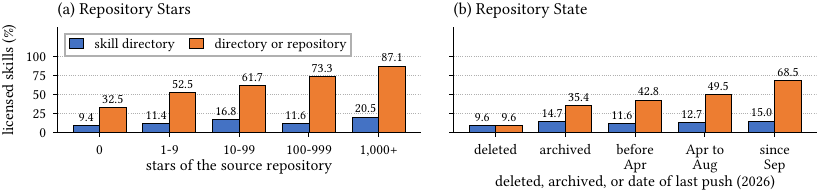}
\caption{\rev{RQ1: Licensed SkillsMP Skills by Repository Stars and State}}
\label{fig:rq1-repo}
\end{figure}

\rev{\textbf{\ding{186} Unlicensed skills in use.}
Licenses are missing at every level of popularity. Figure~\ref{fig:rq1-repo}a groups the 694,429 SkillsMP skills with a listing record by the stars of their repository and counts the licenses in the skill directory and those in the directory or the repository. Skills in popular repositories include a license more often, but even at 1,000 or more stars only 20.5\% have one in their own directory, while 87.1\% have one in the directory or the repository. Unlicensed skills are smaller than licensed ones, but many of them contain code. On ClawHub an unlicensed skill has a median of three files, against six for a licensed one, and 40.4\% of the unlicensed skills bundle executable scripts, against 58.0\%. On SkillsMP their median size is 6.5 KB, against 13.0 KB. Both groups are used equally often. Unlicensed ClawHub skills have a median of 701 downloads, against 696 for licensed ones, and they account for 51.2 of the 69.5 million downloads and for 12,828 of the 17,571 skills with 1,000 or more downloads.}

\rev{Licensing also relates to whether a skill is still maintained. Figure~\ref{fig:rq1-repo}b groups the SkillsMP skills by the state of their repository in December 2026. Of the skills whose repository was updated since September, 68.5\% have a license in the directory or the repository. The share falls to 42.8\% when the last update was before April and to 35.4\% when the repository is archived. The license of a deleted repository can no longer be observed, but the skill directories alone show the same pattern, with 9.6\% licensed in deleted repositories against 15.0\% in recently updated ones.}

\begin{finding}
\textbf{Finding 3:} \rev{Whether a skill is licensed depends on how it was packaged.} Skills flagged suspicious by the security scanner are licensed more often than clean ones, \rev{only 1.6\% of the confirmed malicious skills are licensed,} the most-installed quartile is licensed no more often than the least, and the strongest predictor is whether the author publishes in bulk from a repository. \rev{A license therefore reflects how a skill was packaged and does not indicate that it was reviewed.}
\end{finding}

A declaration that exists may still disagree with the other declarations the same skill carries. RQ2 examines whether they agree.

\subsection{RQ2: Consistency of Co-Existing License Signals}
\label{sec:rq2}

\begin{figure}[t]
\centering
\includegraphics[width=\linewidth]{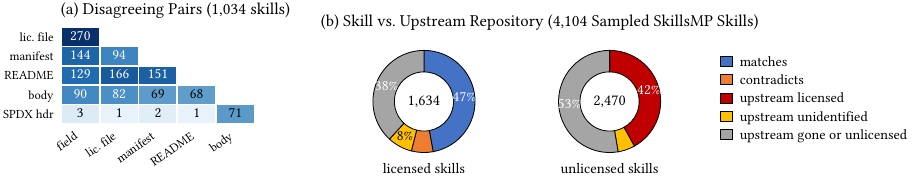}
\caption{RQ2: Where License Signals Disagree}
\label{fig:rq2}
\end{figure}

RQ1 counted each skill's declarations. RQ2 asks whether they agree when a skill carries more than one, and whether a skill's licensing is preserved at five seams between its author and its consumer, which are the locations inside one skill directory, references to license files, the registry's platform label, the upstream repository a skill was scraped from, and identical copies of a skill in different sources. The first, second, and last cover all analyzed skills, the platform seam covers the 61,492 ClawHub skills that carry a label, and the upstream seam covers a stratified sample of 5,000 SkillsMP skills, 2,000 drawn at random among skills with a declaration and 3,000 among skills without, all outside the samples used to develop the rules, of which 4,104 resolve to a source repository. \rev{For the skills without a license, we also check the repositories of all 862,301 SkillsMP skills.} Table~\ref{tab:rq2} gives each seam's size and disagreement rate, and Figure~\ref{fig:rq2} shows two of them.

\begin{table}[t]
\centering
\footnotesize
\caption{RQ2: Agreement of License Signals at Five Seams}
\label{tab:rq2}
\setlength{\tabcolsep}{5pt}
\renewcommand{\arraystretch}{0.92}
\begin{tabular}{@{}llrr@{}}
\toprule
Seam & Signals compared & Compared & Disagree \\
\midrule
Inside the skill & declarations at two or more locations & 17,930 skills & 5.8\% \\
File reference & declaration that defers to a license file vs.\ shipped files & 2,043 skills & file absent \\
Platform label & ClawHub \texttt{license} field vs.\ author declarations & 17,601 skills & 87.7\% \\
Upstream & licensed skill vs.\ repository license & 882 skills & 12.7\% \\
 & unlicensed skill vs.\ repository with a license & \rev{748,843 skills} & \rev{42.8\% lost} \\
Copies & identical \texttt{SKILL.md} in two sources & 13,389 pairs & 3.4\% \\
\bottomrule
\end{tabular}
\end{table}

\textbf{\ding{182} Inside the skill.}
Of the 18,010 skills that declare at two or more locations, 17,930 have identifiable licenses at both, and 16,896 (94.2\%) state the same license everywhere. The 1,034 that disagree (5.8\%) fall into four kinds. In 425 skills the locations pair licenses of different strength, most often a proprietary notice against MIT in 129 skills or against Apache-2.0 in 98, or a copyleft license against MIT. Another 382 pair different permissive licenses, 277 of them Apache-2.0 against MIT, whose patent terms differ. A further 143 pair MIT with MIT-0, which drops the attribution obligation, and 84 list an extra license at one location. The frontmatter field and the license file disagree most often, in 270 pairs, followed by the license file against the README in 166 and the manifest against the README in 151 (Figure~\ref{fig:rq2}a). When strengths differ, no location is reliably the strict one. The weaker terms sit in the frontmatter field in 119 of these skills, the manifest in 104, the license file in 94, and the README in 73, some at several locations. The rate is the same on both platforms, 5.6\% on ClawHub and 5.8\% on SkillsMP.

\begin{finding}
\textbf{Finding 4:} \rev{The locations of one skill can state different licenses.} When a skill states its license in more than one place, 5.8\% disagree and 425 of them change the obligations, and no location is reliably the strict one. A reader of any one location, whether the field that tools parse or the license file, may be reading the weaker terms.
\end{finding}

\textbf{\ding{183} References to files that are not shipped.}
Among unlicensed skills, 2,043 do name a license. Their declaration defers to a license file (``Complete terms in LICENSE.txt'') absent from the directory. Of these, 1,958 are on SkillsMP, where the aggregator copies a skill subdirectory and leaves the repository's license file behind. The referenced file is not delivered to the installer.

\textbf{\ding{184} The platform label.}
ClawHub attaches a \texttt{license} field to 61,492 of its 75,775 skills, and every one holds the same value, \texttt{MIT-0}, the value its policy imposes. For 43,891 skills the author states nothing and only the label exists. For the 17,601 skills whose author does state a license, the label contradicts the author 15,434 times (87.7\%) and agrees 2,167 times. The contradicted declarations include 13,719 permissive licenses, 12,612 of them MIT, relabeled to a license without attribution, 1,239 proprietary notices, 261 AGPL and 62 GPL declarations, and 51 non-commercial Creative Commons terms, each relabeled as MIT-0, which imposes no obligation. \rev{The label comes from the platform's policy.} Since March 7, 2026 the publishing documentation states that all skills published on ClawHub are licensed under MIT-0 and that conflicting license terms must not be added to SKILL.md~\cite{clawhubdocs}, yet 15,434 skills carry such terms. \rev{The policy did not change how authors license their skills. Of the 13,376 skills whose latest version was published before the policy, 24.3\% declare another license, and of the 62,399 published after it, 25.1\% do. Only 2,012 of the later skills (3.2\%) declare MIT-0 alone.} \rev{A consumer of these skills therefore faces two signals that contradict each other.}

\begin{finding}
\textbf{Finding 5:} \rev{The registry label states the platform's policy, which often differs from the author's license.} It takes one value, MIT-0, for every labeled skill, so it says nothing about the skill, and it contradicts 87.7\% of the authors who declare, presenting 1,613 proprietary, copyleft, and non-commercial skills as freely reusable. The policy forbids conflicting terms, yet 15,434 skills carry them.
\end{finding}

\textbf{\ding{185} The upstream repository and copies.}
For 4,104 SkillsMP skills we compared the skill with the GitHub repository it was scraped from (Figure~\ref{fig:rq2}b). We call such an origin traceable when the listing names the repository, even if the repository has since been deleted, because the license endpoint of the GitHub API reports a deleted repository and a repository without a license in the same way. Of the 1,634 licensed skills, 770 match the repository license, 112 contradict it, 128 have an upstream license file that GitHub cannot identify, and 624 descend from a repository that is gone or unlicensed. Among the 882 contradictions and matches, 12.7\% contradict. Of the 112, 90 swap licenses of equal strength, typically MIT and Apache-2.0, 16 state weaker terms than the repository, including MIT above AGPL-3.0 and GPL-3.0 repositories, and 6 state stronger terms. Of the 2,470 unlicensed skills, 1,036 (41.9\%) descend from a repository that holds a license the skill does not carry, 133 from one whose license file is unidentifiable, and 1,301 (52.7\%) from a repository that is gone or never had a license. Absence therefore has two causes of nearly equal size.

\begin{figure}[t]
\centering
\includegraphics[width=\linewidth]{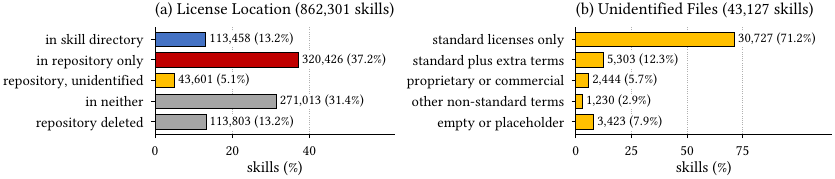}
\caption{\rev{RQ2: Licenses in the Repositories of SkillsMP Skills}}
\label{fig:rq2-repo}
\end{figure}

\rev{The loss follows from how SkillsMP distributes skills. A repository often contains multiple skills, but SkillsMP packages only the subdirectory of each skill, so a license at the repository root stays behind. Figure~\ref{fig:rq2-repo}a shows where the license of each SkillsMP skill is. Among the 748,843 skills lacking a license in their own directory, 320,426 (42.8\%) should have inherited one from their repository, including 18,170 from AGPL-3.0 or GPL-3.0 repositories whose copyleft obligations no longer reach the user. Another 43,601 skills come from 6,064 repositories whose license file GitHub cannot identify. We retrieved the files of 6,034 of these repositories and scanned them with ScanCode (Figure~\ref{fig:rq2-repo}b). Most of them contain standard licenses, either several in one file or one mixed with extra text, which prevents GitHub from recognizing them. Many of these skills therefore also lost a license that their author had stated.}

The copy seam shows the same loss. In all, 13,389 SKILL.md files appear verbatim in two sources, and 12,930 (96.6\%) carry the same license in both. Of the 459 that differ, 452 are licensed in one source and unlicensed in the other, because the license lived in a sibling file that one source did not copy. The lost licenses are mostly MIT (374) and Apache-2.0 (54), plus 7 MIT-0 and 3 AGPL-3.0.

\begin{finding}
\textbf{Finding 6:} Many unlicensed skills were licensed by their authors. \rev{On SkillsMP, 320,426 unlicensed skills (42.8\%) come from a licensed repository}, and when one SKILL.md appears in two sources, 452 of the 459 differing cases lack only the sibling license file. \rev{The share of unlicensed skills therefore includes licenses that were lost in distribution.}
\end{finding}

Of the 135,170 licensed skills, 1,034 contradict themselves and 15,434 are contradicted by their registry. RQ3 examines the same declarations across versions.

\subsection{RQ3: Evolution of Declarations Over Time}
\label{sec:rq3}

\begin{figure}[t]
\centering
\includegraphics[width=\linewidth]{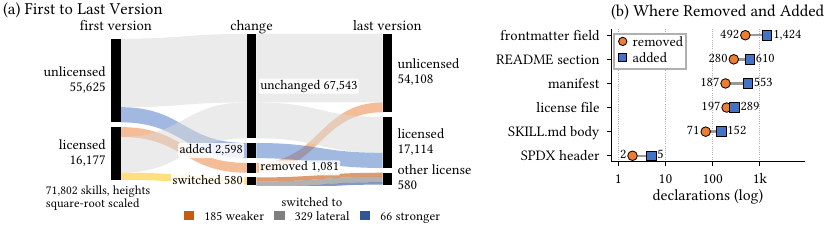}
\caption{RQ3: License Changes across Versions}
\label{fig:rq3}
\end{figure}

RQ1 and RQ2 describe the latest version of each skill. RQ3 asks whether a skill's licensing remains the same across its versions. The skill dataset keeps every version it observed, so for the 71,802 skills with two or more versions, 245,065 versions in all, we ran \ToolName on every version and compared each skill's first observed version with its last. Of these, 45,759 have two versions, 10,052 three, and 15,991 four or more. We count three kinds of change, a license \emph{added} where the first version had none, \emph{removed} where the last has none, and \emph{switched} where both have one and they differ. Comparing consecutive versions shows how often a skill changes more than once (Figure~\ref{fig:rq3}).

\textbf{\ding{182} How much changes.}
Between first and last version, 4,259 skills (5.9\%) changed their licensing, while 14,516 licensed and 53,027 unlicensed skills kept their state. Among them, 2,598 added a license, 1,081 removed one, and 580 switched from one license to another (Figure~\ref{fig:rq3}a). Additions outnumber removals 2.4 to 1, and many of them arrive outside the frontmatter field. Of the additions, 1,424 appear in the field, 610 in a README section, 553 in a manifest, and 289 as a new license file, some at more than one location. The registry changes more than the aggregator, 9.2\% of ClawHub's multi-version skills against 3.1\% of SkillsMP's, and vendors sit in between at 8.9\% (22 additions, no removal). Consecutive versions change more often than first and last versions indicate. In all, 4,765 skills changed between consecutive versions at least once, 719 of them twice or more, and 506 changed and later changed back, so a comparison of first and last versions alone misses one change in nine.

\textbf{\ding{183} What a change looks like.}
Removals are concentrated among few authors. The 1,081 removals come from 532 authors, and the three largest account for 32.5\%, whereas the 2,598 additions come from 1,330 authors with the largest three at 9.8\%. Removed declarations stood in the frontmatter field in 492 skills, the README in 280, a license file in 197, and a manifest in 187, again some at more than one location (Figure~\ref{fig:rq3}b). Of the removed declarations, 54 were proprietary, copyleft, or non-commercial terms that disappeared without replacement. The 580 switches weaken the terms more often than they tighten them (Figure~\ref{fig:rq3}a). Of the 580, 329 move between licenses of the same strength class, 146 of them from MIT to MIT-0, 65 from MIT to Apache-2.0, and 23 from MIT-0 back to MIT (the strength classes are coarser than the families of Table~\ref{tab:bg-spectrum}, and MIT and MIT-0, which differ only in attribution, share one). Another 185 move to weaker or unidentifiable terms, 114 of them from a proprietary notice to MIT and 32 from BSD-3-Clause to a text that no longer identifies a license, and 66 tighten, 20 from MIT to proprietary and 16 from MIT to GPL-3.0. Twenty of these switches add a second license, 10 from Apache-2.0 to Apache-2.0 with MIT and 10 from MIT to MIT with GPL-3.0. Like removals, switches come in batches, from 270 authors with the largest three at 33.6\%. None of these changes is visible to a consumer who checked the license at install time, and no update path reports them.

\textbf{\ding{184} When changes happen.} The change rate grows with the number of releases. Among skills with two versions, 3.5\% changed their licensing, against 6.3\% of those with three and 12.6\% of those with four or more. Counting every consecutive-version change, 1,571 removals and 1,016 switches occurred, and both arrive in bursts. Batches of five or more changes by one author on one day hold 30.2\% of the removals and 51.8\% of the switches, and the largest batches are 139 removals and 125 switches in a single day. Most changes accompany a rewrite. At 87\% of the removals, 81\% of the switches, and 75\% of the additions the SKILL.md body changed in the same release, \rev{so a license is usually lost when the skill is rewritten.} Some changes are corrected. A restored license followed 272 removals after a median of 2.0 days, 191 of them within a week, and 183 switches were reverted after a median of 9.3 days.

\begin{finding}
\textbf{Finding 7:} \rev{Licenses change when skills are republished in bulk.} One multi-version skill in 17 changes its licensing, half of the switches and a third of the removals arrive in same-day batches from one author, and a switch weakens the terms 2.8 times as often as it tightens them. \rev{These changes are side effects of republishing,} and nothing on the update path reports them.
\end{finding}

RQ4 examines whether the obligations that are declared can be satisfied together.

\subsection{RQ4: License Conflicts within and across Skills}
\label{sec:rq4}

\begin{figure}[t]
\centering
\includegraphics[width=\linewidth]{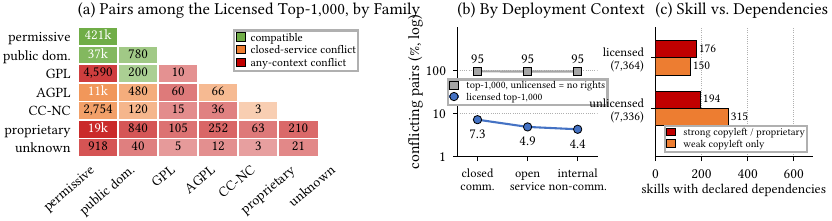}
\caption{RQ4: License Conflicts within and across Skills}
\label{fig:rq4}
\end{figure}

\rev{An agent installs several skills together, so the product built on it must satisfy all of their licenses at once. RQ4 therefore asks whether the obligations that skills declare can be satisfied together. It counts a conflict only when two licenses cannot both hold, and a GPL-3.0 skill can therefore use an Apache-2.0 component. We judge conflicts with a lookup table. For each of the 66 licenses that the run reports after aliasing, the table records whether the license permits, requires, or forbids eight terms, which are commercial use, modification, closed-source redistribution, attribution, the same license for derived works, source disclosure for network services, a patent grant, and hosting as a service.} \rev{The table reconciles} the choosealicense~\cite{choosealicense}, SPDX~\cite{spdx2021}, and LiDetector~\cite{xu2023lidetector} catalogs\rev{, and} every reported conflict names the term that fails. We test two scopes, obligations \emph{within} one skill, between the licenses its own locations state, and obligations \emph{across} skills that an agent installs together (Figure~\ref{fig:rq4}).

\textbf{\ding{182} Within one skill.}
RQ2 counted the skills whose locations name different licenses. RQ4 asks a narrower question, whether the named licenses can both be satisfied, since two licenses can differ in name and strength without contradicting each other. Of the 17,801 skills that state a license in the term database at two or more locations (of the 17,930 identifiable in RQ2), \rev{333 (1.9\%) name two licenses of which one does not permit the other. Whether such a pair conflicts depends on its direction. The license file and the SPDX headers govern the shipped content, and the other locations declare terms over it. Content under a permissive license can be declared under stricter terms, but strict content cannot be declared under a permissive license. In 156 skills the declaration permits what the shipped license does not, most often MIT above a proprietary license file in 38 skills and above an AGPL-3.0 file in 17. Another 102 skills contain declarations that contradict each other, most often MIT and a proprietary notice in 45 skills. The other 75 differ only in the reverse direction and are therefore compatible. In total, 258 skills (1.4\%) state terms that cannot both hold. Among the 156, a reader of the field, manifest, or README sees looser terms, and the file that governs the content says otherwise. The README stands above such a file in 68 skills, and the frontmatter field and the manifest in 53 each. The rate is 1.8\% on ClawHub (107 of 6,073) and 1.3\% on SkillsMP (150 of 11,711).}

\begin{finding}
\textbf{Finding 8:} \rev{When a skill's own declarations conflict, the shipped license is usually the stricter one. One multi-location skill in 69 states terms that cannot both hold. In 156 of these 258 skills the declaration promises more than the shipped license grants, most often MIT above a proprietary or AGPL-3.0 license file. The locations read first understate the obligations, and installers never open the file that states them.}
\end{finding}

\textbf{\ding{183} Across skills.}
\rev{Which skills a product installs is not public. We therefore simulate a closed-source commercial agent service, which is the setting of hosted agent products. The service draws from} the 1,000 most-downloaded ClawHub skills with a known license (4.79 million installs, at least 2,461 each)\rev{, and we test all 499,500 pairs}. Of these pairs, 36,297 (7.27\%, 7.05\% download-weighted) contain an obligation this deployment cannot meet. Because each of the 37 restrictive members (3.7\%) conflicts in every pair it enters, \rev{the pairwise rate measures how often an installer meets one of them.} Only the 165 redistribution conflicts below arise from the combination itself. The 37 restrictive members are 21 proprietary notices, 12 AGPL skills, 3 Creative Commons non-commercial skills, and one unidentifiable license. The 25 members that forbid commercial use or grant no rights account for 24,675 pairs, and the 12 AGPL members for 11,922 pairs whose network-copyleft term reaches a service that runs them modified, with the 300 pairs that join both groups counted in each. Figure~\ref{fig:rq4}a colors each cell by the worst outcome among its pairs. The 958 permissive and public-domain members compose freely with each other, and every closed-service conflict involves one of the four restrictive families. \rev{Less strict deployments lower the rate only in part (Figure~\ref{fig:rq4}b).} Opening the service's source releases only the AGPL obligations and leaves 24,675 pairs (4.94\%) in conflict. An internal, non-commercial deployment still conflicts on 21,747 pairs (4.35\%), because 22 members are proprietary or unidentifiable declarations that grant no rights under any scenario. A smaller class of 165 pairs cannot be redistributed as one derivative work under any deployment, because they combine share-alike licenses of different families in 81 pairs or Apache-2.0 with GPL-2.0 in 84, whose patent clause GPL-2.0 does not admit. These redistribution conflicts are counted apart from the three deployment contexts, and they are why the GPL cells in Figure~\ref{fig:rq4}a are marked as well. \rev{These rates describe potential conflicts, because registry data does not record which skills are installed together.}

\rev{The rate is similar for smaller and larger sets.} For the top 100, 250, 500, 2,000, and 5,000 licensed skills it lies between 5.6\% and 9.8\%, and over all 18,575 ClawHub skills with metadata and a known license it rises to 14.1\%, because restrictive declarations are more common in the long tail (1,359 members, 7.3\%). The 37 restrictive members of the top-1,000 account for 171,440 installs (3.6\% of the set), 5 of them rank in the top 100, and the most installed is a proprietary notice at rank 26 with 13,220 installs.

Including unlicensed skills changes the result. Among the 1,000 most-downloaded ClawHub skills overall, 766 state no license and grant no rights, so 474,524 pairs (95.0\%) contain an unlicensed skill or one of the 7 proprietary and 3 AGPL members among the rest. For an installer, these 766 unlicensed skills, far more than the 37 restrictive licenses, account for most unusable pairs.

\textbf{\ding{184} Dependencies.}
Skills also compose with the software they declare as dependencies. In the skill dataset, 21,755 skills ship a package manifest (\texttt{package.json}, \texttt{requirements.txt}, or \texttt{pyproject.toml}), from which we read the declared runtime dependencies. Development dependencies and lock files are left out, because the former are not distributed with the skill and the latter list transitive packages the author did not declare. The manifests declare 68,716 runtime dependencies on 6,527 distinct packages, and for 5,455 packages (83.6\%) the npm registry or PyPI reports a license that maps to the term database. A dual-licensed package is read under its most permissive license, which the consumer may choose. In total, 14,700 skills have at least one such dependency, 7,364 licensed and 7,336 unlicensed. Dependency licenses are almost all permissive (59,687 of 68,716 mentions), against 519 mentions of GPL or AGPL, 768 of LGPL, MPL, EPL, or OFL, and 80 of proprietary terms.

We compare each skill's declared license with each dependency's license using the same rule as within one skill. A dependency counts as a conflict when it is under GPL or AGPL and the skill declares a license of another family, since strong copyleft requires the combined work to carry the same license, or when it forbids commercial use or hosting or grants no rights while the skill's license permits them. A dependency under LGPL, MPL, EPL, or OFL \rev{counts as an inherited obligation,} because these licenses permit use under a different license and bind only the component, the modified files, or the font. Whether importing a package makes a skill a derivative work is unsettled, and we follow prior license-compatibility studies~\cite{kapitsaki2017compat,xu2023pypi} in treating a declared runtime dependency as part of the combined work. Of the 7,364 licensed skills, 176 (2.4\%) conflict with a dependency, 152 of them declaring a permissive license over a GPL or AGPL package, most often MIT over GPL-3.0 in 61 skills and over AGPL-3.0 in 39, 26 promising more than a dependency allows, 7 of them MIT over a proprietary package, and 2 pairing GPL-2.0 with Apache-2.0, with 4 skills in two kinds (Figure~\ref{fig:rq4}c). A further 150 carry only inherited obligations, most often MIT over LGPL-3.0 in 89 skills. Of the 7,336 unlicensed skills, 509 (6.9\%) depend on copyleft code, 194 on GPL or AGPL, among them 49 on \texttt{python-apt} under GPL-2.0 and 31 on \texttt{ebooklib} under AGPL-3.0. These skills grant no rights while carrying obligations that reach their users.

Skills also name other skills. In the frontmatter, 1,548 skills list other skills in a \texttt{skills}, \texttt{required\_\allowbreak skills}, or \texttt{depends\_\allowbreak on} field, 4,561 references in all. We resolve a reference only to a skill in the same repository or from the same publisher, because short names such as \texttt{memory} occur in many repositories, and 2,289 references from 862 skills resolve. In 1,929 of them neither side states a license, 54 licensed skills require an unlicensed one, 19 unlicensed skills require a licensed one, and the 287 references with both sides licensed contain no conflict, since every such pair joins two permissive licenses.

\begin{finding}
\textbf{Finding 9:} \rev{A few popular skills cause most conflicts.} In the licensed top-1,000, 37 restrictive skills (3.7\%) make 7.3\% of all pairs unusable in a closed commercial service, \rev{and once} unlicensed skills count as granting no rights, 95\% of pairs contain a member with unknown or restrictive terms. Every conflict is checkable from metadata, and neither the specification nor any marketplace we studied defines such a check.
\end{finding}

\section{Discussion}
\label{sec:discussion}

\subsection{Implications}
\label{sec:implications}

\begin{figure}[t]
\centering
\includegraphics[width=\linewidth]{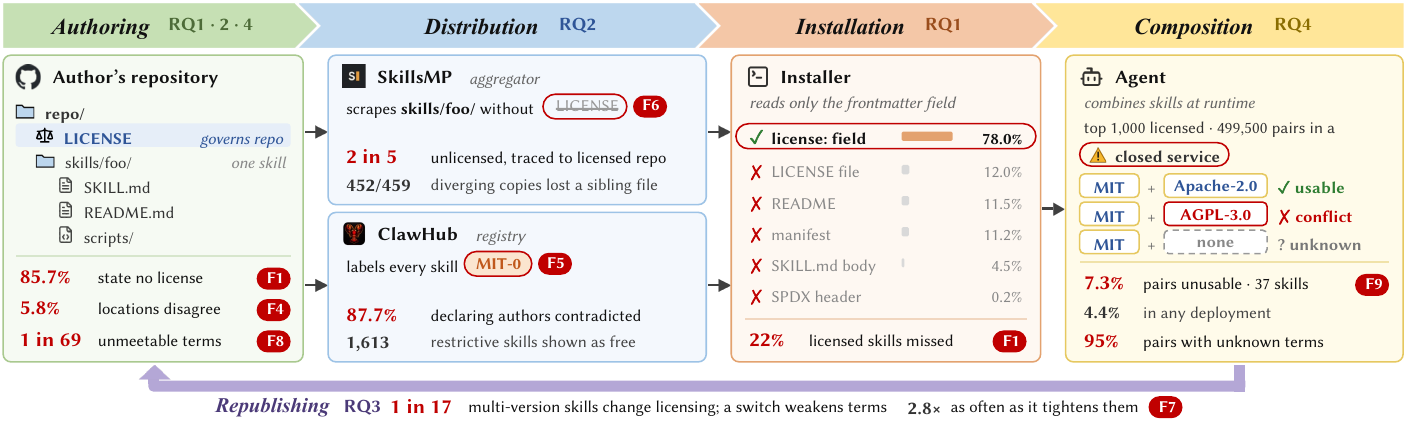}
\caption{Where a Skill's License Is Lost on Its Way to an Agent}
\label{fig:seams}
\end{figure}

Figure~\ref{fig:seams} summarizes how a skill's license changes over its life cycle, from authoring through distribution and installation to composition in an agent, with the measurement of each RQ placed at the stage it concerns. At authoring, 85.7\% of skills state no license, and those that state one at several locations disagree in 5.8\% of cases (RQ1, RQ2). At distribution, the aggregator drops the repository's license file for two in five unlicensed \rev{SkillsMP} skills, and the registry overwrites 87.7\% of author declarations with its \texttt{MIT-0} label (RQ2). At installation, the single field that installers read misses 22\% of licensed skills (RQ1). At composition, 7.3\% of pairs among the most-installed licensed skills cannot be used together in a closed service, and no stage checks this (RQ4). Republishing changes the licensing of one multi-version skill in 17 (RQ3). Each stage therefore loses or distorts license information in its own way, and each has a remedy that package ecosystems already apply.

\textbf{Authoring and distribution.} Three stages put the license in the wrong place or replace it, and each needs one change. \ding{182}~Skill authors state the license in the repository root, while every later stage distributes only the skill directory, and 452 of the 459 identical skills that differ in licensing between two sources differ because one copy lacks the license file. Authors should put an SPDX identifier in the frontmatter field and the license text in the directory next to SKILL.md. \ding{183}~Aggregators copy the directory and leave the repository's license file behind. Copying that file into the indexed directory, or recording its SPDX identifier in the index, would restore most of the licenses that two in five unlicensed SkillsMP skills lost. \ding{184}~The registry overwrites. ClawHub's \texttt{MIT-0} policy presents 1,613 proprietary, copyleft, and non-commercial skills as freely reusable. A registry that imposes one license on everything it hosts should reject conflicting declarations at publish time, and one that does not should display the author's declaration, validate it against SPDX, and leave the field empty when the author states nothing, as package registries already do.

\textbf{Installation and composition.} Two actors can check what the earlier stages leave. \ding{182}~Agent runtimes read one field and miss 22\% of the skills that state a license. A runtime should read all six locations as \ToolName does, check the combined obligations of the installed set against the deployment it runs in, and repeat the check on update, which RQ4 shows finds a conflict in one pair out of 14 among the most-installed licensed skills. \ding{183}~The specification leaves the \texttt{license} field free text and says nothing about the other five locations. It should validate the field against SPDX expressions and \texttt{NOASSERTION}, state which location takes precedence when they disagree, and let a skill scope declarations per layer, since prose, code, and data in one directory already carry different licenses. The community discussion that motivated this study~\cite{discussion379} asks for this guidance, and the most recent skills-protocol proposal still makes no provision for license metadata~\cite{atskills2026}.

\subsection{\rev{Practical Impact}}
\label{sec:impact}

\rev{We reported our findings to the maintainers of ClawHub and SkillsMP in December 2026. SkillsMP confirmed the issue and has since changed its indexing pipeline, which now records the repository license and shows it when a skill declares none. SkillsMP reports that 41.9\% of the about 4.74 million skills in its catalog now inherit a standard license from their repository, which is close to the 37.2\% that we measured in RQ2. Our results describe the index before this change.}

\subsection{Ethical Considerations}
\label{sec:ethics}

All data was collected from public endpoints that the three sources expose to any visitor, and the collection was spread over nine months so that it did not affect other users. Every skill in the dataset is a publicly listed directory, we record no personal data beyond the public handle an author publishes under, and we quote only license statements. Our findings describe what a skill declares and where, and carry no legal conclusion about any author, platform, or deployment.

\section{Threats to Validity}
\label{sec:threats}

\ding{182}~\emph{Construct validity.} We count a skill as licensed only when a file in its own directory states terms for its content, so a license that sits only at the repository root is excluded. We measure the directory because it is what an installer receives\rev{, and RQ2 reports the repository licenses separately. The conflict check within a skill assumes that the license file and the SPDX headers govern the shipped content}. The term database encodes the 66 reported licenses by hand, and \rev{the conflicts we report are compliance risks at the level of license terms.} Whether an agent's output derives from a skill's prose is unsettled law, so the conflict definitions use the conservative reading. \rev{The dependency check reads each package's current registry license, which may differ from the license of the version a manifest pins,} and it treats a declared runtime dependency as part of the combined work, as prior compatibility studies do. \ding{183}~\emph{Internal validity.} \ToolName can miss or misattribute a declaration. The evaluation sample is stratified by the tool's output, so precision (99.7\%) and the negative predictive value (99.8\%) transfer to the skill dataset, whereas recall and accuracy do not, because licensed skills are one in two in the sample and one in seven in the dataset. Weighting the two error rates by the dataset's split gives a recall of about 98.8\% and moves the licensed rate from 14.3\% to about 14.5\%. The labels come from two experts who read every skill in full, so an error that both missed would go uncounted. The \rev{comparison of licensed skills with their repositories} in RQ2 rests on a stratified sample of 4,104 skills, so its rates carry sampling error of about 2 points. The group comparisons in RQ1 cover the 68,995 ClawHub skills with registry metadata. Deduplication keeps one copy per SKILL.md within a source, so copies that differ only in a sibling license file are represented by one of them, and the copy seam in RQ2 suggests such differences are rare (459 of 13,389 pairs). \ding{184}~\emph{External validity.} The skill dataset is not complete. SkillsMP capped its API at 500 requests per day, so our crawl stopped at 1,097,670 of the more than two million skills it lists, and skills published outside GitHub and ClawHub are not covered. Of the collected skills, 83,202 (7.0\%) could not be analyzed, most often because the repository \rev{or the skill directory had been removed from GitHub}. Every comparison is made within the analyzed set, so the missing skills affect only the \rev{overall licensed rate}, which would rise from 14.3\% to 15.5\% if they were licensed at twice the observed rate.

\section{Related Work}
\label{sec:related}

\subsection{Licensing in Software and AI Artifacts}
Software license research built the license infrastructure that package
ecosystems rely on~\cite{li2025slr}. Identification moved from
sentence matching and rule sets~\cite{german2010sentence,scancode,licensee} to
LiDetector's term-and-attitude model~\cite{xu2023lidetector} and to
LLM-assisted analysis~\cite{cui2025llmlicense,chang2025licover}. On top of
identified licenses sit compatibility automation~\cite{kapitsaki2017compat},
incompatibility detection and resolution at ecosystem
scale~\cite{xu2023pypi,xu2023liresolver}, and SBOM
provenance~\cite{xia2023sbom,stalnaker2024boms}. Xu et al.\ showed that license
variants defeat fixed knowledge bases in PyPI~\cite{xu2025variants}. \ToolName
reuses the matching layer and the term model of this line and adds rules for
six declaration locations, which skills need and packages do not, because a skill
\rev{states its license in free text spread over the directory.}

Empirical studies \rev{measure which licenses open-source projects use~\cite{wu2024licenseusage}
and how these licenses evolve~\cite{dipenta2010evolution}. They} show that developers change licenses often
and document the change poorly~\cite{vendome2015usage,vendome2015adopt},
misunderstand the licenses they pick~\cite{almeida2017understand}, adopt
non-OSI terms at scale~\cite{meloca2018nonosi}, borrow code across license
boundaries~\cite{golubev2020borrow}, and keep inconsistent license information
within one project~\cite{wu2017inconsist,wolter2023inconsist}\rev{, which leads to license conflicts~\cite{cui2023conflict}}. German et
al.\ audited how licenses survive packaging into
distributions~\cite{german2010audit}. RQ1 to RQ3 revisit prevalence, within-artifact consistency, and evolution in
the skill ecosystem, with two differences the package studies did not face. The
artifact usually ships without a license file, and the platform that
distributes it writes its own label over the author's.

Licensing research also reaches AI artifacts. ModelGo analyzes machine-learning
licenses~\cite{duan2024modelgo}, Longpre et al.\ audit training-dataset
licensing~\cite{longpre2024audit}, \rev{Pepe et al.\ study how Hugging Face models document their
licenses~\cite{pepe2026huggingface},} and behavioral-use clauses bring use
restrictions into AI licensing~\cite{mcduff2024behavioral}. For prompt-like
artifacts, prior work asks whether models leak training
data~\cite{carlini2021extract} or infringe code licenses in their
output~\cite{yu2023codeipprompt}, how to protect prompts as
assets~\cite{vanwyk2023protect}, and how to govern public-sector
prompts~\cite{mushkani2026commons}. These are the \emph{generation} and
\emph{protection} questions. \rev{This paper studies licensing across the agent skill ecosystem as a whole.}

\subsection{Supply-Chain and Agent-Ecosystem Studies}
The security community has mapped what flows through package ecosystems, from
attack taxonomies~\cite{ohm2020backstabber,ladisa2023sok} and ecosystem-scale
threat measurements~\cite{zimmermann2019smallworld,zahan2022weaklinks,duan2021towards}
to detection tooling~\cite{sejfia2022amalfi}. Skill ecosystems are receiving
the same treatment, with vulnerability
studies~\cite{liu2026wild,liu2026malicious,hossain2026skillvetbench},
supply-chain attacks through skill
files~\cite{saha2026skillmd,schmotz2026skillinject} building on indirect
prompt injection~\cite{abdelnabi2023notwhat}, least-privilege
enforcement~\cite{wu2026skillscope}, and architecture
surveys~\cite{li2026secureskills,xu2026skillsurvey}. The MCP ecosystem is
under parallel
measurement~\cite{hasan2025mcpglance,guo2025mcpmeasure,majeed2026mcpapps,li2025mcppriv}.
Closest to our method, Zhu et al.\ measure clone reuse across
skills~\cite{zhu2026latentreuse}, and Wang et al.\ show that individually safe
skills compose into unsafe pairs~\cite{wang2026collide}. These studies ask what
a skill can do to its host, whereas we ask what a host may do with a skill and
add the version dimension. SkillCorpus filters skills by repository license
identifier~\cite{wang2026skillcorpus}, a signal that RQ2 shows is often absent
from the distributed skill.

\section{Conclusion}
\label{sec:conclusion}

\rev{This paper presents the first large-scale empirical study of licensing in agent skill ecosystems. We built \ToolName to read the six locations where a skill can state its license and analyzed 942,417 skills. Most skills reach their users without a license. Many authors did state one, but it is lost when an aggregator separates the skill from its repository or contradicted when a registry applies its own label. The licenses that remain can change between versions, and some of them cannot be satisfied together when an agent combines several skills. No stage between the author and the agent checks for these problems. Package ecosystems already have the remedies, which are validated license metadata, author declarations that are preserved during distribution, and license checks at installation. SkillsMP changed its index after our report, which shows that platforms can adopt such remedies in practice.}


\bibliographystyle{ACM-Reference-Format}
\bibliography{references}

\end{document}